\documentclass[conference,10pt]{IEEEtran}
\usepackage{cite}
\usepackage{amsmath,amssymb,amsfonts}
\usepackage{graphicx}
\usepackage{placeins}
\usepackage{xcolor}
\usepackage[normalem]{ulem} 
\usepackage{booktabs,array,tabularx,multirow,makecell}
\usepackage{threeparttable}
\usepackage{textcomp,url}
\usepackage{enumitem}
\usepackage{caption}
\usepackage[hidelinks]{hyperref}
\hypersetup{pdftitle={TAME: Training-Free Approximate Multiplier Error Compensation for Transformer Accelerators},
  pdfauthor={Chang Meng, Xiangfei Hu, Yuyang Ye, Nirvana Meratnia}} 

\usepackage[a4paper, total={184mm,239mm}]{geometry}
\usepackage{multicol}
\IEEEoverridecommandlockouts

\allowdisplaybreaks

\usepackage{listings}
\usepackage{enumitem}
\setlist{nolistsep}
\setlist[itemize]{leftmargin=1em}
\setlist[enumerate]{leftmargin=1.2em}

\makeatletter
\g@addto@macro\normalsize{%
\setlength\abovedisplayskip{2pt}
\setlength\belowdisplayskip{2pt}
\setlength\abovedisplayshortskip{2pt}
\setlength\belowdisplayshortskip{2pt}%
}
\makeatother

\newcommand{\METHOD}{TAME}

\newcommand{\tit}[1]{{\textit{#1}}}
\newcommand{\tbf}[1]{{\textbf{#1}}}

\begin{document}
\title{\METHOD{}: Training-Free Approximate Multiplier\\Error Compensation for Transformer Accelerators}
\author{
    \IEEEauthorblockN{Chang Meng$^{1}$, Xiangfei Hu$^{2}$, Yuyang Ye$^{3}$, and Nirvana Meratnia$^{1}$}
    \IEEEauthorblockA{$^{1}$Eindhoven University of Technology, Eindhoven, The Netherlands,
    $^{2}$Southeast University, Nanjing, China}
    \IEEEauthorblockA{$^{3}$The Chinese University of Hong Kong, Hong Kong, China}
    \IEEEauthorblockA{Emails: c.meng@tue.nl, 220246811@seu.edu.cn, yuyangye@cuhk.edu.hk, n.meratnia@tue.nl}
}
\maketitle

\begin{abstract}
Approximate multipliers (AxMs) offer a promising way to reduce power consumption and latency in AI accelerators.
When AxMs are used in transformer models such as large language models (LLMs) and vision transformers (ViTs),
AxM errors accumulate across layers and degrade model accuracy.
Existing methods recover accuracy in ViTs through AxM-aware retraining,
but retraining LLMs is prohibitively expensive.
To address this,
we propose \METHOD{}, a training-free AxM error compensation technique.
\METHOD{} introduces scale and bias parameters for each approximate general matrix multiplication (GEMM)
so that its output closely matches the exact GEMM output.
We fit these parameters from a small calibration set using regularized closed-form regression,
without gradient computation or weight updates.
\METHOD{} is the first training-free error compensation method for integer AxMs in transformers
and the first to enable integer AxMs in billion-parameter LLMs.
On ViTs,
\METHOD{} is 11.1$\times$ faster in average runtime than
the state-of-the-art retraining method TransAxx, while achieving slightly higher average accuracy.
On LLMs,
\METHOD{} calibrates Llama-2-7B in 1.4 hours on an RTX 4090 GPU with almost no accuracy loss.
The corresponding AxM-based systolic-array core
reduces area, delay, and power by up to {24.0\%}, 19.8\%, and {34.9\%}, respectively.
\end{abstract}


\section{Introduction}

Transformer-based models,
such as \tit{vision transformers (ViTs)} and \tit{large language models (LLMs)},
have become a foundation of modern AI systems~\cite{xu2025resource}.
However, their high computational cost leads to high latency and power consumption,
limiting efficient deployment on edge platforms.

A large fraction of transformer inference cost comes from the linear layers in attention and feedforward blocks,
which involve many \tit{general matrix multiplications (GEMMs)}.
Approximate computing can reduce GEMM hardware cost through
\tit{approximate multipliers (AxMs)}, which trade accuracy for lower area, delay, and power~\cite{han2013approximate}.
Their errors, however, accumulate within GEMMs and propagate through deep transformer layers, degrading model accuracy.

To reduce AxM-induced errors, prior work has explored
AxM design~{\cite{mrazek2016design,ahmadinejad2021energy,qian2021approximate,hu2024configurable,yin2021design,zhang2024framework,meng2026tram}}
and AxM-aware retraining~\cite{danopoulos2022adapt,gong2023approxtrain,meng2025gradient,yu2024toward} to recover \tit{neural network (NN)} accuracy.
TransAxx~\cite{danopoulos2025transaxx} applies integer AxMs to ViTs
and uses AxM-aware retraining to recover accuracy.
Although retraining is practical for a small ViT,
retraining LLMs is prohibitively expensive.

The retraining cost motivates our study of training-free error compensation.
We propose \METHOD{},
a \underline{t}raining-free \underline{a}pproximate \underline{m}ultiplier \underline{e}rror compensation method for transformer accelerators.
\METHOD{} fits per-channel scale and bias parameters from exact and approximate GEMM outputs on a small calibration set.
It uses regularized closed-form linear regression, requiring no gradient computation or model weight updates.

Prior work has established training-free AxM error compensation in NNs.
Tasoulas et al.~\cite{tasoulas2020weight} compensate for mean convolution errors through filter-bias updates based on weight-dependent AxM error statistics.
Zervakis et al.~\cite{zervakis2021control,zervakis2025leveraging} use
input-dependent control variates derived from analytical AxM error models.
Unlike these prior methods,
\METHOD{} jointly fits per-channel scale and bias parameters from a small calibration set,
addressing both scaling errors and mean shifts in approximate GEMM outputs.
This fitting supports arbitrary integer AxM designs{, including those generated by approximate logic synthesis~\cite{hashemi2018blasys,sun2026eals,mrazek2017evoapprox8b,meng2020alsrac,meng2024efficient},} without requiring an analytical AxM error model.
Our main contributions are as follows:
\begin{itemize}
    \item
    We propose \METHOD{},
    the first training-free error compensation method for integer AxMs in transformer models,
    enabling their efficient deployment in billion-parameter LLMs.

    \item
    We fit per-channel scale and bias parameters to match approximate GEMM outputs
    to exact outputs using a small calibration set.
    The closed-form fitting proceeds block-sequentially using compensated upstream activations, requiring no analytical AxM error model.
    We also regularize scale parameters to further improve model accuracy.

    \item
    We design a hardware implementation of \METHOD{} that folds scale into dequantization and bias into accumulator initialization,
    requiring no additional inference arithmetic.
    
\end{itemize}
Experimental results show that on ViTs, \METHOD{} is $11.1\times$ faster in average runtime than TransAxx while achieving slightly higher average accuracy.
On Llama-2-7B with 1KX5, fitting and selection take 1.4 hours on a single RTX 4090 GPU with almost no accuracy loss.
The corresponding systolic-array core reduces area, delay, and power by {24.0\%}, 19.8\%, and {34.9\%}, respectively.
\METHOD{} is open-source and available at \url{https://github.com/changmg/TAME}.


\begin{figure*}[tb]
\begin{minipage}[t]{1.0\textwidth}
\centering
\includegraphics[width=\textwidth]{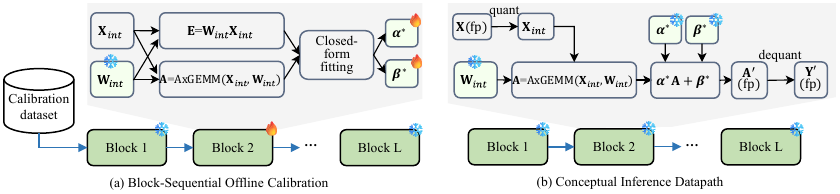}
\caption{Block-sequential calibration and conceptual inference datapath.
Fire icons indicate {the block and parameters being calibrated}, and snowflake icons indicate fixed blocks or parameters.
{The hardware datapath is integer-based, as described in Section~\ref{sec:method:hw}.}}
\label{fig:calibration}
\end{minipage}
\end{figure*}

\section{Preliminaries}\label{sec:prel}



\tbf{Transformer basics.}
A transformer model~\cite{vaswani2017attention} consists of a stack of $L$ blocks.
Each block contains a \tit{multi-head attention} subblock
and a \tit{feedforward network} subblock.
Attention projects the input into queries, keys, and values
and applies an output projection.
The feedforward subblock contains linear layers separated by nonlinearities.
In both subblocks, the linear layers are implemented as GEMMs.

A typical \tit{LLM decoder block} has 7 linear layers,
comprising 4 attention projections (query, key, value, and output)
and 3 feedforward projections (gate, up, and down).
A typical \tit{ViT block} has 4 linear layers, comprising
a fused query-key-value projection, an output projection,
and 2 feedforward layers.

\tbf{Quantization and approximate GEMM.}
For efficient inference,
weights and activations can be quantized to low-bit integers.
For a quantized transformer linear layer,
let $\mathbf{W}_\text{int}\!\in\!\mathbb{Z}^{M\times N}$ be the quantized weight matrix
and $\mathbf{X}_\text{int}\!\in\!\mathbb{Z}^{N\times K}$ the quantized activation matrix.
Here, $M$, $N$, and $K$ denote the numbers of output channels, input channels, and tokens, respectively.
The \tit{exact integer GEMM output} is
$\mathbf{E}\! =\! \mathbf{W}_\text{int}\,\mathbf{X}_\text{int} \!\in\! \mathbb{Z}^{M\times K}$,
where each element is
$E_{mk} = \sum_{n=1}^{N} W_{mn} X_{nk}$, with the $\text{int}$ subscript omitted for matrix elements.

This paper assumes \tit{symmetric quantization},
where 
no zero-point correction is used.
\tit{Dequantization} gives the \tit{floating-point (FP)} output
$Y_{mk} = s_{W}\cdot s_{X}\cdot E_{mk}$,
where $s_{W}$ and $s_{X}$ are the corresponding weight and activation scales, respectively.
Their granularity depends on the quantization scheme and may be per-layer, per-channel, or per-token.

An AxM replaces the exact product $a\times b$
with an approximate product $\operatorname{AM}(a, b)$.
Using AxMs for all products in the integer GEMM yields the \tit{approximate GEMM}
{$\mathbf{A} = \operatorname{AxGEMM}(\mathbf{X}_\text{int},\,\mathbf{W}_\text{int}) \!\in\! \mathbb{Z}^{M\times K}$},
where each element is
$A_{mk} = \sum_{n=1}^{N}\operatorname{AM}(X_{nk}, W_{mn})$.



\section{\METHOD{} Method: Offline Calibration}\label{sec:method:calibration}

This section describes how to fit per-channel scale and bias parameters to compensate for the AxM-induced errors.
We first derive a closed-form solution for each linear layer, then extend the fitting to the full model.
Finally, we introduce scale regularization to further improve model accuracy.

\subsection{Scale-and-Bias Fitting for Each Linear Layer}\label{sec:method:scalebias}

\METHOD{} uses scale and bias parameters to compensate for AxM-induced errors in GEMMs.
The scale captures the multiplicative relationship between approximate and exact GEMM outputs, 
while the bias aligns the average compensated output with the average exact output.
We assign separate scale and bias parameters to each output channel.

For fitting, we use a small calibration set of images for ViTs or token sequences for LLMs.
For each linear layer, we compute exact and approximate GEMM outputs $\mathbf{E}$ and $\mathbf{A}$ from the same quantized weight and activation matrices $\mathbf{W}_\text{int}$ and $\mathbf{X}_\text{int}$, as shown in Fig.~\ref{fig:calibration}(a).
From these outputs, we fit per-channel scale and bias vectors $\boldsymbol{\alpha},\boldsymbol{\beta}\!\in\!\mathbb{R}^{M}$, where $M$ is the number of output channels.
The fitted parameters compensate the approximate output for channel $m$ and token $k$ as
\begin{equation}\label{eq:compensation}
A'_{mk} = \alpha_m\, A_{mk} + \beta_m.
\end{equation}

Let $K$ denote the total number of tokens across the calibration samples.
We fit each channel $m$ independently by minimizing the mean squared error between its compensated and exact integer GEMM outputs
\begin{equation}\label{eq:obj}
\min_{\alpha_m,\beta_m} \frac{1}{K} \sum_{k=1}^{K}(\alpha_m A_{mk}+\beta_m-E_{mk})^2.
\end{equation}
Ordinary least squares yields the solution
\begin{equation}\label{eq:closed_form}
\alpha_m^* = \frac{\operatorname{Cov}[A_m, E_m]}{\operatorname{Var}[A_m]}, \qquad
\beta_m^* = \overline{E}_m - \alpha_m^*\, \overline{A}_m,{\rule[-11.4pt]{0pt}{0pt}}
\end{equation}
where $\overline{A}_m$ and $\overline{E}_m$ are the mean approximate and exact outputs for channel $m$ across all calibration tokens.
$\operatorname{Var}[A_m]$ is the variance of approximate outputs in channel $m$, and $\operatorname{Cov}[A_m,E_m]$ is their covariance with the corresponding exact outputs.

These statistics are computed from 4 per-channel running averages
$\overline{A}_m$, $\overline{E}_m$, $\overline{A_m^2}$, and $\overline{A_mE_m}$,
updated incrementally over calibration samples.
To avoid division by zero, we use bias-only compensation when $\operatorname{Var}[A_m]\!<\!\tau$ ($\tau\!=\!10^{-8}$ in our implementation), setting $\alpha_m^*\!=\!1$ and $\beta_m^*\!=\!\overline{E}_m\!-\!\overline{A}_m$.
The fitting requires no gradient computation {or }weight updates.

After calibration, the parameters remain fixed during inference and compensate each approximate GEMM output before dequantization, as shown in Fig.~\ref{fig:calibration}(b).
Although Fig.~\ref{fig:calibration}(b) shows FP compensation,
Section~\ref{sec:method:hw:absorb} describes how the fitted parameters are implemented in hardware using integers.

\subsection{Block-Sequential Calibration for the Full Model}\label{sec:method:procedure}

As described in Section~\ref{sec:prel}, a ViT or an LLM contains $L$ transformer blocks.
To extend the fit in Eqs.~\eqref{eq:obj}{ and~}\eqref{eq:closed_form} from a single linear layer to the full model, 
we calibrate these blocks from first to last.
Each block receives activations from the already-compensated preceding blocks.

Within each block, we group linear layers that share inputs and have no data dependencies on one another.
Layers in the same group can therefore be calibrated in parallel.
For LLMs, the 4 groups are 1) query/key/value projections, 2) attention output projection, 3) gate/up projections, and 4) down projection.
For ViTs, the 4 groups are 1) fused query/key/value projection, 2) attention output projection, 3) first feedforward layer, and 4) second feedforward layer.

We calibrate each block's groups in order, applying each group's fitted scale and bias parameters before collecting fitting statistics for the next group.
For example, we fit the correction for the LLM down projection (group 4) using activations from the compensated gate and up projections (group 3).
After all groups in the block are calibrated, a forward pass through the compensated block produces the inputs for the next block.

A calibration run uses one block-level forward pass over the calibration set per group to collect fitting statistics,
giving $4L$ fitting passes for $L$ blocks.
Processing one block at a time also reduces GPU memory usage{, because only the current block needs to reside on the GPU}.



\subsection{Regularization of the Scale Parameter \texorpdfstring{$\alpha$}{alpha}}\label{sec:method:regularization}


{In Eq.~\eqref{eq:compensation}, }the scale $\alpha_m$ amplifies or attenuates the approximate GEMM output before bias correction.
Scales that are too large or too small can change subsequent layers' computations, reducing model accuracy.
However, Eq.~\eqref{eq:obj} only evaluates the current layer's local error and does not consider downstream effects on model accuracy,
so it may favor scales that improve the local fit but impair model accuracy.

To control these scaling effects,
we use bias-only compensation as an empirically motivated reference.
Prior work has shown effective accuracy recovery through mean-error bias correction in NNs~\cite{tasoulas2020weight}, corresponding to the scale parameter $\alpha_m=1$ in our formulation.
Thus, we augment Eq.~\eqref{eq:obj} with a penalty on $(\alpha_m-1)^2$ to push $\alpha_m$ toward 1.
For a linear layer $\ell$, the regularized objective is
\begin{equation}\label{eq:regularized_obj}
\begin{aligned}
& \min_{\alpha_m,\beta_m}
\frac{1}{K}\sum_{k=1}^{K}
(\alpha_m A_{mk}+\beta_m-E_{mk})^2
+\lambda_\ell(\alpha_m-1)^2, \\
& \text{where }
\lambda_\ell=\gamma\cdot\operatorname*{median}\limits_{c=1,\dots,M}\operatorname{Var}[A_c].
\end{aligned}
\end{equation}
Here, $\lambda_\ell$ is the layer-specific penalty weight, {$\gamma\in[0,\infty]$ }is a dimensionless {\tit{regularization strength} }shared by all layers of the model, and $c$ indexes the $M$ output channels of layer $\ell$.
The median variance adjusts the penalty to account for differences in output variance across layers.
The regularized objective has the closed-form solution
\begin{equation}\label{eq:regularized_solution}
\begin{aligned}
\alpha_m^* = \frac{\operatorname{Cov}[A_m,E_m]+\lambda_\ell}
                  {\operatorname{Var}[A_m]+\lambda_\ell}, \quad
\beta_m^* = \overline E_m-\alpha_m^*\overline A_m.
\end{aligned}{\rule[-11.4pt]{0pt}{0pt}}
\end{equation}
Setting $\gamma\!=\!0$ recovers the unregularized fit in Eq.~{\eqref{eq:closed_form}},
while increasing finite $\gamma$ pulls the scale toward 1.
Setting $\gamma\!=\!\infty$ gives bias-only compensation, with $\alpha_m=1$ and $\beta_m=\overline E_m-\overline A_m$.

We select the regularization strength $\gamma^*$ for each model/AxM configuration from a fixed candidate set $\Gamma$ based on model-level performance.
For each candidate $\gamma \in \Gamma$, we restart from the same quantized model and apply the block-sequential calibration procedure in Section~\ref{sec:method:procedure} to the same fitting samples.
We evaluate each calibrated model on a selection dataset,
which is disjoint from both fitting and final test data.
For ViTs, we select the candidate whose calibrated model achieves the highest classification accuracy, breaking ties by lower cross-entropy.
For LLMs, we select the candidate yielding the lowest perplexity.

\section{\METHOD{} Method: Hardware Implementation}\label{sec:method:hw}


This section shows how to fold the scale parameters $\boldsymbol{\alpha}^*$ into the existing dequantization datapath and incorporate the bias parameters $\boldsymbol{\beta}^*$ by accumulator initialization in a systolic array without extra \tit{multiply-accumulate (MAC)} operations.

\begin{figure*}[!tb]
\begin{minipage}[t]{1.0\textwidth}
\centering
\includegraphics[width=0.85\linewidth]{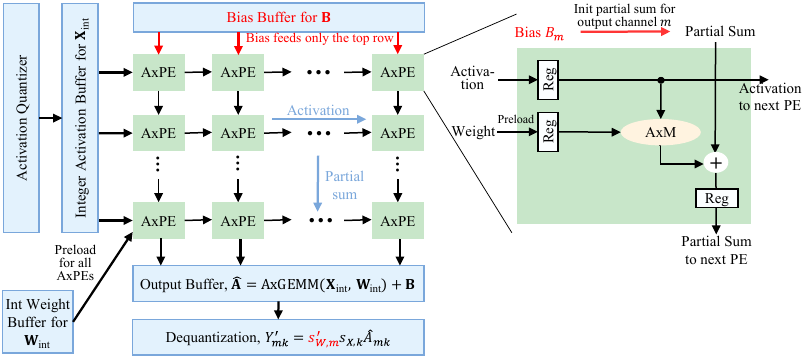}
\caption{Compensation in a weight-stationary systolic array with per-channel partial sums initialized to $B_m$ and outputs dequantized using the modified scale $s'_{W,m}$.{
Red marks the parts that \METHOD{} adds or changes, and the right side shows the datapath of one AxPE.}}
\label{fig:systolic}
\end{minipage}
\end{figure*}

\subsection{Folding Scale and Bias into the Existing Datapath}\label{sec:method:hw:absorb}

To fold the fitted scale $\boldsymbol{\alpha}^*$ into the existing datapath, we start from the dequantization formula of an exact integer GEMM.
{Its }output $E_{mk}$ is dequantized as
{$Y_{mk} = s_{W,m} \cdot s_{X,k} \cdot E_{mk}$},
where $s_{W,m}$ and $s_{X,k}$ are the {weight scale of output channel $m$ and the activation scale of token $k$}.
Replacing exact multipliers with AxMs changes the integer GEMM output from $E_{mk}$ to $A_{mk}$.
Then, after applying the compensation in Eq.~\eqref{eq:compensation},
the dequantized output becomes
{$Y'_{mk} = s_{W,m} \cdot s_{X,k} \cdot {(\alpha_m \, A_{mk} + \beta_m)}$}, 
which{ the hardware should compute}.

A direct implementation requires two extra FP operations per output element, a multiplication by $\alpha_m$ and an addition of $\beta_m$.
To avoid these operations, we factor out $\alpha_m$ to obtain{
\begin{equation*}
Y'_{mk} = (s_{W,m} \cdot \alpha_m) \cdot s_{X,k} \cdot \left(A_{mk} + \frac{\beta_m}{\alpha_m}\right).
\end{equation*}}

We {fold }$\alpha_m$ {into the dequantization }by defining the modified weight scale
$s'_{W,m} = s_{W,m} \cdot \alpha_m$,
which replaces the original weight scale $s_{W,m}$.
To implement the bias with integer arithmetic,
we round {$\beta_m/\alpha_m$ }to the nearest integer
to form the per-channel integer bias
{$B_m = \operatorname{round}(\beta_m/\alpha_m)$}.
Then, the compensated output becomes
\begin{equation}\label{eq:hw_output}
Y'_{mk} \approx s'_{W,m} \cdot s_{X,k} \cdot \hat{A}_{mk},\text{ where }\hat{A}_{mk} = A_{mk} + B_m.
\end{equation}
{The rounding shifts each output by at most $|\alpha_m|/2$ in accumulator units, independent of $N$, and all results in Section~\ref{sec:result} include it.
}Eq.~\eqref{eq:hw_output}
retains the standard quantized inference structure,
replacing $s_{W,m}$ with $s'_{W,m}$
and initializing the accumulator to $B_m$ instead of zero.
Both parameters are precomputed offline.
The implementation reuses the existing arithmetic datapath without extra MACs and
requires storage for one integer bias per output channel.
\subsection{Integrating Compensation Parameters into a Systolic Array}\label{sec:method:hw:systolic}

We implement Eq.~\eqref{eq:hw_output} in a weight-stationary systolic array~\cite{xu2023survey}, shown in Fig.~\ref{fig:systolic}.
The array consists of \tit{approximate processing elements (AxPEs)}.
Each AxPE holds one weight element from $\mathbf{W}_\text{int}$,
which is preloaded from the weight buffer and remains stationary during {the }GEMM.
Each column corresponds to one output channel $m$.
Input activations are quantized into integers and flow rightward through the rows.
Partial sums flow downward through the columns.

The right side of Fig.~\ref{fig:systolic} shows the internal datapath of an AxPE.
Its AxM takes the incoming activation as its first operand and the registered weight as its second,
and its adder accumulates the approximate product into the incoming partial sum before forwarding the result downward.
The bias buffer highlighted in red {stores the integer biases $\mathbf{B}$ and }initializes the partial sum at the top of column $m$ to $B_m$ instead of zero. 
The accumulated output at the bottom of column $m$ is therefore
{$\hat{A}_{mk} = \sum_{n} \operatorname{AM}(X_{nk}, W_{mn}) + B_m = A_{mk} + B_m$}.
This applies the bias through the existing accumulation datapath, 
requiring one integer preload per output channel without extra MACs or clock cycles.
The output buffer collects these accumulated results for dequantization.
Finally, the modified weight scale $s'_{W,m}$ replaces $s_{W,m}${, so the dequantization produces the compensated output in Eq.~\eqref{eq:hw_output}}.


\FloatBarrier
\begin{table}[bt]
\centering
\small
\setlength{\tabcolsep}{5pt}
\caption{{Errors of the signed 8-bit multipliers and costs of the $8\times8$ systolic-array cores synthesized with the ASAP7 library}.} 
\label{tab:hardware}
\begin{tabular}{l|rrr|rrr}
\bottomrule
\multirow{2}{*}{{Multiplier}} & \multicolumn{3}{c|}{Multiplier error} & \multicolumn{3}{c}{{Systolic-array core}} \\
 & \makecell{ER\\(\%)} & \makecell{NMED\\(\%)} & MaxED & \makecell{Area\\($\mu$m$^2$)} & \makecell{Delay\\(ns)} & \makecell{Power\\(mW)} \\
\hline
Exact& 0.0  & 0.0000 & 0   & 3160.68   & {1.094} & {21.34} \\
1KV9 & 68.8 & 0.0065 & 17  & {2949.83} & {0.878} & {16.89} \\
1KVP & 74.8 & 0.0508 & 137 & {2768.60} & {0.877} & {16.37} \\
1KVQ & 84.2 & 0.0557 & 161 & {2682.41} & {0.877} & {15.73} \\
1L2H & 74.6 & 0.0814 & 255 & {2547.80} &  0.878  & {14.45} \\
1KX5 & 91.9 & 0.1545 & 449 & {2403.18} & {0.877} & {13.89} \\
\toprule
\end{tabular}
\end{table}

\begin{table*}[!tb]
\centering
\small
\setlength{\tabcolsep}{5pt}
\renewcommand{\arraystretch}{1}
\begin{threeparttable}
\caption{{Top-1 accuracy on the ImageNet validation set} and runtime for {four ViTs and three AxMs}.
\tbf{Bold} marks the highest accuracy and the lower runtime in each row.}
\label{tab:vit}\label{tab:vit:exact}
\begin{tabular}{l|l|rrlrrr|rr}
\bottomrule
\multirow{2}{*}{ViT model} & \multirow{2}{*}{AxM} & \multicolumn{6}{c|}{ImageNet top-1 accuracy (\%)} & \multicolumn{2}{c}{Runtime (s)} \\
 & & \makecell{No com-\\pensation\tnote{\textdagger}} & \makecell{TransAxx\\\cite{danopoulos2025transaxx}} & \multicolumn{1}{c}{\makecell{\makecell{\METHOD{}\tnote{\textdaggerdbl}}}} & {\makecell{\METHOD{}\\($\gamma\text{=}0$)}} & \makecell{Scale-only\\($\gamma\text{=}0,\beta\text{=}0$)} & \makecell{Bias-only\\($\gamma\text{=}0,\alpha\text{=}1$)} & {TransAxx} & {\METHOD{}} \\
\hline\hline
\multirow{3}{*}{\makecell[l]{\textbf{DeiT-small}\\FP32 79.86\%\\Exact W8A8 79.35\%}} & 1KV9 & 57.38 & 77.70 & \textbf{77.76} ($\gamma^*\text{=}3$) & 75.85 & 0.20 & 77.57 & 401 & \textbf{48} \\
 & 1KVP & 29.50 & \textbf{77.03} & 76.63 ($\gamma^*\text{=}1$) & 75.84 & 0.16 & 75.57 & 400 & \textbf{48} \\
 & 1L2H & 34.97 & 76.94 & \textbf{77.05} ($\gamma^*\text{=}1$) & 76.98 & 72.73 & 76.57 & 400 & \textbf{48} \\
\hline
\multirow{3}{*}{\makecell[l]{\textbf{DeiT-base}\\FP32 81.98\%\\Exact W8A8 81.48\%}} & 1KV9 & 64.28 & 79.75 & 79.88 ($\gamma^*\text{=}30$) & 76.72 & 0.10 & \textbf{79.89} & 1348 & \textbf{110} \\
 & 1KVP & 7.58 & 79.25 & \textbf{79.31} ($\gamma^*\text{=}1$) & 78.37 & 0.12 & {78.94} & 1347 & \textbf{111} \\
 & 1L2H & 14.57 & 79.50 & \textbf{80.24} ($\gamma^*\text{=}1$) & 80.13 & 74.15 & 79.89 & 1347 & \textbf{110} \\
\hline
\multirow{3}{*}{\makecell[l]{\textbf{ViT-small}\\FP32 81.38\%\\Exact W8A8 80.11\%}} & 1KV9 & 55.21 & 78.14 & {\textbf{78.46} ($\gamma^*\text{=}\infty$)} & 62.48 & 0.13 & {\textbf{78.46}} & 401 & \textbf{48} \\
 & 1KVP & 1.73 & \textbf{77.31} & 74.65 ($\gamma^*\text{=}1$) & 72.56 & 0.17 & 59.20 & 400 & \textbf{48} \\
 & 1L2H & 2.13 & \textbf{77.21} & 75.19 ($\gamma^*\text{=}0$) & 75.19 & 65.10 & 64.66 & 400 & \textbf{48} \\
\hline
\multirow{3}{*}{\makecell[l]{\textbf{ViT-base}\\FP32 85.10\%\\Exact W8A8 84.52\%}} & 1KV9 & 11.40 & 77.80 & \textbf{78.57} ($\gamma^*\text{=}3$) & 72.46 & 0.01 & 77.79 & 1349 & \textbf{110} \\
 & 1KVP & 0.10 & 75.95 & \textbf{79.98} ($\gamma^*\text{=}1$) & 76.98 & 0.12 & 79.56 & 1350 & \textbf{110} \\
 & 1L2H & 0.11 & 76.91 & \textbf{82.08} ($\gamma^*\text{=}1$) & 81.95 & 33.26 & {80.55} & 1348 & \textbf{110} \\
\hline\hline
\multicolumn{2}{c|}{Arithmetic mean} & 23.25 & 77.79 & \textbf{78.32} & 75.46 & 20.52 & 75.72 & 874 & \textbf{79} \\
\toprule
\end{tabular}
\begin{tablenotes}[para,flushleft]
    \footnotesize
    \item[\textdagger] {Measured with} the TransAxx code{ before retraining}.
    \item[\textdaggerdbl] $\gamma^*$ is \METHOD{}'s selected regularization strength in Eq.~\eqref{eq:regularized_obj}.
\end{tablenotes}
\end{threeparttable}
\end{table*}

\section{Experimental Results}\label{sec:result}


We evaluate \METHOD{} on ViTs and LLMs.
Unless otherwise stated, we apply 8-bit symmetric quantization to both weights and activations{, denoted W8A8}.
Within these quantized models, AxMs replace only the weight--activation products in the query/key/value and attention-output projections and the feedforward linear layers.
These linear layers account for most MACs in LLMs~\cite{zou2025axcore}.
All experiments run on a single NVIDIA RTX 4090 GPU with 24\,GB VRAM.


\subsection{Hardware Evaluation}\label{sec:result:hw}

{For each multiplier in Table~\ref{tab:hardware}, we synthesize an $8\times 8$ systolic array as shown }in Fig.~\ref{fig:systolic}, using Design Compiler~\cite{synopsys2024synopsys} with the {7\,nm ASAP7 }library~\cite{clark2016asap7}.
To isolate the hardware cost of approximate GEMM,
we report only {the costs of the systolic-array core.
They exclude the buffers, the activation quantizer, and the dequantization logic}.{
The weights are held at the array's input ports, so the AxPE weight registers in Fig.~\ref{fig:systolic} are also excluded.}
Post-synthesis power is estimated by Design Compiler at a 1.2\,ns clock period.

Table~\ref{tab:hardware} compares multiplier errors and array hardware costs for an exact signed 8-bit multiplier and {five }signed 8-bit AxMs{ from EvoApproxLib}~\cite{mrazek2017evoapprox8b}.
We compute the error metrics over all {$2^{16}$ input pairs, each with equal weight}.
ER is the fraction of {pairs with an incorrect product}, NMED is the normalized mean absolute error,
and MaxED is the maximum absolute error.{
ER and NMED are measured by VACSEM~\cite{meng2024vacsem}.}
Among these AxMs, 
1KX5 has the largest NMED of 0.1545\%, and its {systolic-array core }reduces area, delay, and power by {24.0\%}, 19.8\%, and {34.9\%}, respectively{, relative to the exact core}.

\subsection{Comparison on ViTs}\label{sec:result:vit}\label{sec:result:accuracy}\label{sec:result:ablation}

We compare \METHOD{} with TransAxx~\cite{danopoulos2025transaxx}, a state-of-the-art AxM-aware retraining method for ViTs.
The comparison covers {four }models, DeiT-small and DeiT-base~\cite{touvron2021training}{as well as }ViT-small and ViT-base~\cite{dosovitskiy2021image}.
Each model is evaluated with 1KV9, 1KVP, and 1L2H, giving 12 model/AxM configurations.
Table~\ref{tab:vit} reports top-1 accuracy on the full ImageNet ILSVRC2012 validation set and runtime for each configuration, alongside FP32 and exact W8A8 reference accuracies.

{Like TransAxx}, we use per-layer symmetric W8A8 quantization for both weights and activations.
With this coarse quantization granularity, the exact W8A8 baselines are less accurate than FP32.
We {run the TransAxx code on the same four pretrained models with the} \tit{timm} ImageNet preprocessing~\cite{wightman2019timm}.
TransAxx retrains for one epoch on 100\,000 ImageNet training images using the Adam optimizer with a learning rate of $5\times10^{-5}$ and a batch size of 128.
\METHOD{} instead fits per-channel scale and bias parameters for each linear layer using 256 ImageNet training images.
Following Section~\ref{sec:method:regularization}, we select $\gamma^*$ from $\Gamma=\{0,1,3,30,\infty\}${, using 1\,024 held-out training images as the selection set}.

As shown in Table~\ref{tab:vit},
applying AxMs without compensation reduces average accuracy to 23.25\%.
Both \METHOD{} and TransAxx recover much of this loss, achieving average accuracies of 78.32\% and 77.79\%, respectively.
\METHOD{} exceeds TransAxx by 0.53\% on average and achieves higher accuracy in 9 of the 12 configurations.
Its largest advantage occurs on ViT-base with 1L2H, where it achieves 82.08\% versus 76.91\% for TransAxx, a gain of 5.17\%.

The average runtimes for \METHOD{} and TransAxx are 79\,s and 874\,s, respectively, corresponding to an $11.1\times$ speedup.
\METHOD{}{'s} runtime includes setup, {the }parameter fitting for all five {$\gamma$ }candidates, and {the forward passes on the selection set}.
TransAxx{'s} runtime covers {its }retraining.
Both runtimes exclude {quantization and the }accuracy evaluation on the \mbox{ImageNet} validation set.
\METHOD{} achieves this speedup using only forward passes and closed-form parameter fitting{ on 1\,280 rather than 100\,000 training images}, with no backward passes or model weight updates.

To examine how scale $\boldsymbol \alpha$, bias $\boldsymbol \beta$, and regularization strength $\gamma$ contribute to accuracy recovery, we compare \METHOD{} with three variants in Table~\ref{tab:vit}.
The unregularized \METHOD{} variant jointly fits scale and bias with $\gamma=0$ in Eq.~\eqref{eq:regularized_obj}.
Scale-only and bias-only also set $\gamma=0$, additionally fixing $\beta_m=0$ and $\alpha_m=1$, respectively.
Bias-only compensation is equivalent to the $\gamma=\infty$ endpoint of Eq.~\eqref{eq:regularized_obj}
{and follows} the mean-error correction principle in~\cite{tasoulas2020weight},
although~\cite{tasoulas2020weight} targets CNNs instead of ViTs or LLMs.
All compensation variants use the same fitting images and the same initial quantized model.

{Selecting $\gamma^*$ instead of fixing $\gamma=0$ raises} the average ViT accuracy from 75.46\% to 78.32\%.
The largest gain occurs for ViT-small with 1KV9, where accuracy increases from 62.48\% to {78.46\%}.
In this case, the selected strength is $\gamma^*=\infty$, fixing all scales at {1 }and yielding the bias-only result.
For ViT-small with 1L2H, however, unregularized scale-and-bias fitting achieves 75.19\% versus 64.66\% for bias-only compensation.
These cases show that the benefit of scale fitting depends on the model/AxM configuration.

{In Table~\ref{tab:vit}, \METHOD{} is 2.60\% more accurate than bias-only compensation on average and more accurate in 10 of the 12 configurations.}
{With 1KV9 and 1KVP, scale-only compensation reaches at most 0.20\% accuracy, which shows} that a multiplicative correction alone is insufficient in these cases.


\begin{table*}[!tb]
\centering
\small
\setlength{\tabcolsep}{3pt}
\begin{threeparttable}
\caption{LLM PPL with and without \METHOD{} compensation and zero-shot accuracy after applying \METHOD{}.
``Exact'' denotes the W8A8KV16 baseline with exact multipliers.
\tbf{Bold} marks results matching or improving on the corresponding exact baseline.
$\gamma^*$ is \METHOD{}'s selected regularization strength in Eq.~\eqref{eq:regularized_obj}.}
\label{tab:llm}
\begin{tabular}{c|c|r|rr|rrrrrrr|r}
\bottomrule
\multirow{2}{*}{\makecell{LLM\\model}} & \multirow{2}{*}{\makecell{Multi-\\plier}} & \multirow{2}{*}{\makecell{Regulariz.\\strength $\gamma^*$}} & \multicolumn{2}{c|}{WikiText-2 PPL ($\downarrow$)} & \multicolumn{7}{c|}{Zero-shot accuracy (\%, $\uparrow$)} & \multirow{2}{*}{\makecell{\METHOD{}\\runtime{ (s)}}} \\
 & & & No comp. & \METHOD{} & PIQA & HellaS. & \makecell{ARC-E} & \makecell{ARC-C} & WinoG. & BoolQ & {Average} & \\
\hline\hline
\multirow{6}{*}{\makecell{Qwen3-\\0.6B-Base}} & Exact & --- & \multicolumn{2}{r|}{Exact-Mult PPL: 12.79} & 69.31 & 53.81 & 57.79 & 37.71 & 59.67 & 69.24 & 57.92 & --- \\
 & 1KV9 & $\infty$ & $4.2\text{\ensuremath{\times}}10^{6}$ & 12.80 & \textbf{69.64} & \textbf{53.81} & \textbf{58.12} & 37.29 & 58.56 & \textbf{69.27} & 57.78 & 473 \\
 & 1KVP & $0$ & $5.4\text{\ensuremath{\times}}10^{5}$ & 12.82 & \textbf{69.70} & 53.54 & 57.58 & \textbf{37.80} & 58.80 & 68.87 & 57.71 & 470 \\
 & 1KVQ & $0$ & $2.3\text{\ensuremath{\times}}10^{9}$ & 12.83 & 69.21 & 53.69 & \textbf{58.25} & 37.03 & 57.70 & 68.81 & 57.45 & 471 \\
 & 1L2H & $0$ & 20.34 & 13.29 & \textbf{69.70} & 53.14 & \textbf{63.13} & \textbf{38.74} & 58.88 & \textbf{69.36} & \textbf{58.82} & 472 \\
 & 1KX5 & $\infty$ & $1.2\text{\ensuremath{\times}}10^{8}$ & 13.36 & \textbf{69.31} & 53.48 & \textbf{59.81} & \textbf{37.71} & 58.41 & 66.45 & 57.53 & 470 \\
\hline
\multirow{6}{*}{\makecell{Llama-3.2-\\1B}} & Exact & --- & \multicolumn{2}{r|}{Exact-Mult PPL: 9.78} & {74.54} & {63.71} & {60.61} & {35.92} & {60.93} & {63.98} & {59.95} & --- \\
 & 1KV9 & $0$ & $1.6\text{\ensuremath{\times}}10^{6}$ & 9.84 & 73.39 & 63.52 & \textbf{61.07} & 35.67 & 60.62 & \textbf{64.74} & 59.83 & 794 \\
 & 1KVP & $0$ & $2.6\text{\ensuremath{\times}}10^{3}$ & 9.80 & 74.10 & 63.65 & 60.44 & \textbf{36.43} & {60.85} & 63.49 & 59.83 & 794 \\
 & 1KVQ & $0$ & $2.7\text{\ensuremath{\times}}10^{6}$ & 9.83 & 74.10 & 63.60 & {\textbf{60.61}} & \textbf{36.77} & 59.98 & \textbf{64.10} & 59.86 & 793 \\
 & 1L2H & $0$ & 10.05 & 9.86 & \textbf{74.59} & \textbf{63.71} & \textbf{60.90} & \textbf{36.18} & 59.75 & {63.94} & 59.85 & 794 \\
 & 1KX5 & $0$ & $3.1\text{\ensuremath{\times}}10^{6}$ & 11.72 & 71.06 & 59.40 & 53.87 & 33.28 & 58.48 & 62.60 & 56.45 & 792 \\
\hline
\multirow{6}{*}{\makecell{Llama-2-\\7B-hf}} & Exact & --- & \multicolumn{2}{r|}{Exact-Mult PPL: 5.50} & 78.94 & 75.88 & {74.79} & 45.73 & {68.98} & 77.40 & {70.29} & --- \\
 & 1KV9 & {$0$} & $2.6\text{\ensuremath{\times}}10^{4}$ & \textbf{5.50} & 78.89 & {75.81} & {\textbf{74.87}} & \textbf{45.90} & {68.43} & {76.85} & {70.13} & 5\,070 \\
 & 1KVP & {$0$} & {209.49} & \textbf{5.50} & {\textbf{79.05}} & {\textbf{75.89}} & {74.71} & \textbf{45.82} & {68.51} & {\textbf{77.46}} & {70.24} & 5\,072 \\
 & 1KVQ & $\infty$ & $1.2\text{\ensuremath{\times}}10^{5}$ & \textbf{5.50} & {78.78} & {\textbf{75.91}} & {\textbf{74.79}} & {\textbf{46.08}} & {\textbf{69.06}} & {77.25} & {\textbf{70.31}} & 5\,283 \\
 & 1L2H & $\infty$ & {5.59} & 5.52 & 78.78 & \textbf{75.96} & 74.62 & \textbf{45.90} & {68.90} & 77.28 & 70.24 & 5\,150 \\
 & 1KX5 & $\infty$ & $1.6\text{\ensuremath{\times}}10^{5}$ & 5.52 & \textbf{78.94} & 75.76 & \textbf{74.92} & \textbf{45.90} & 68.59 & 77.00 & 70.19 & 5\,150 \\
\toprule
\end{tabular}
\end{threeparttable}
\end{table*}

\subsection{Comparison on Integer AxM-based LLMs}\label{sec:result:llm}

We use post-training quantized models with exact integer multipliers as baselines.
Specifically, we evaluate \METHOD{} on Qwen3-0.6B-Base~\cite{yang2025qwen3}, Llama-3.2-1B~\cite{grattafiori2024llama3}, and Llama-2-7B-hf~\cite{touvron2023llama2}.
We apply the {five }AxMs in Table~\ref{tab:hardware} on top of each GPTQ~\cite{frantar2023gptq} model, giving 15 model/AxM configurations.

The tested LLMs use 16-bit KV caches, per-channel symmetric 8-bit weights quantized with GPTQ, per-token symmetric 8-bit activations, and Hadamard rotation~\cite{ashkboos2024quarot}.
To limit calibration runtime, we select the regularization strength $\gamma$ from $\{0,\infty\}$, corresponding to the unregularized scale-and-bias fit and bias-only endpoint defined in Eq.~\eqref{eq:regularized_obj}, respectively.
For each candidate, we start from the same quantized model and independently fit the compensation parameters using the same 128 WikiText-2~\cite{merity2017pointer} training sequences of {2\,048 }tokens.
We select the $\gamma$ {that yields the }lowest \tit{perplexity (PPL)} on 128 held-out training sequences of the same length, disjoint from both fitting and final test data.

Table~\ref{tab:llm} reports WikiText-2 test PPL and six-task zero-shot accuracy, with $\gamma^*$ denoting the selected regularization strength for each model/AxM configuration.
{The selected regularization strength is $\gamma^*=0$ for all {five }Llama-3.2-1B configurations.
For Llama-2-7B, the selected strength is $\gamma^*=\infty$ for 1KVQ, 1L2H, and 1KX5 and $\gamma^*=0$ for 1KV9 and 1KVP.
This shows that the preferred correction method varies across models, with Llama-3.2-1B consistently favoring unregularized scale-and-bias fitting and Llama-2-7B showing no clear preference.}
Across the 15 configurations, 12 have a negligible PPL increase of at most 0.08 relative to exact multiplication.
On Llama-2-7B, 1KV9, 1KVP, and 1KVQ match the exact multiplier's PPL of 5.50, while 1L2H and 1KX5 reach 5.52.

Average zero-shot accuracy is slightly below the baseline in most configurations.
The largest degradation occurs for Llama-3.2-1B with 1KX5, whose average accuracy drops from {59.95\%} to 56.45\% and PPL rises from 9.78 to 11.72.
This loss may result from incomplete compensation of 1KX5's large multiplication errors,
as it has the highest NMED in Table~\ref{tab:hardware}.
For Qwen3-0.6B-Base{,} 1L2H improves average accuracy by 0.90\% despite higher PPL.
On Llama-2-7B, 1KX5 achieves 5.52 PPL and 70.19\% average accuracy versus 5.50 and {70.29\%} for the baseline.
Its corresponding systolic-array core reduces area, delay, and power by {24.0\%}, 19.8\%, and {34.9\%}, respectively, relative to the exact core in Table~\ref{tab:hardware}.

On a single RTX 4090, \METHOD{} runtimes range from 470 to 473\,s for Qwen3-0.6B-Base, 792 to 794\,s for Llama-3.2-1B, and 5\,070 to 5\,283\,s (1.41 to 1.47 hours) for Llama-2-7B.
These runtimes include fitting and selection for both $\gamma$ candidates and exclude {quantization }and final model evaluation.

For Llama-2-7B, we estimate the cost of TransAxx-style AxM-aware retraining of all model weights using the Adam optimizer.
We assume retraining with {4\,096 }sequences of {2\,048 }tokens for two epochs,
following EfficientQAT's Block-AP data budget~\cite{chen2025efficientqat}.
To fit within the RTX 4090's memory, we profile models truncated to a few decoder blocks.
Extrapolating these profiles to all 32 blocks gives approximately 10.4 hours of computation and 108.3\,GB peak GPU memory with FP32 weights, gradients, and Adam states.
This estimate assumes sufficient GPU memory at the profiled throughput and does not represent a measured end-to-end retraining run.
In contrast, \METHOD{} completes fitting and selection in 1.41 to 1.47\,h, with a peak allocated GPU memory of about {8}\,GB.


\subsection{Extension to FP AxM-based LLMs}\label{sec:result:system}

To compare with an existing compensation method for AxM-based LLMs,
we apply \METHOD{} to AxCore~\cite{zou2025axcore}, a state-of-the-art LLM accelerator using {FP }multiplication approximation.
AxCore uses precomputed constants to reduce errors in approximate FP GEMMs.
Using its open-source W4A16KV16 implementation, we retain this constant compensation and add per-channel scale and bias corrections fitted with \METHOD{}'s regularized procedure.
Similarly, we select the regularization strength $\gamma$ from $\{0,\infty\}$.{
Unlike in the integer experiments, the corrections target the layer outputs of the original FP16 model, so they also reduce the 4-bit weight quantization error.
We apply them to the FP16 GEMM outputs and do not evaluate their hardware cost.}

\begin{table}[tb]
\centering
\small
\setlength{\tabcolsep}{4pt}
\caption{WikiText-2 test PPL ($\downarrow$) for AxCore with output compensation.
\tbf{Bold} marks the best PPL for each model.}
\label{tab:axcore}
\begin{tabular}{lrrl}
\toprule
LLM model & AxCore & \makecell{AxCore+\\bias-only} & \multicolumn{1}{c}{\makecell{AxCore+\\\METHOD{}}} \\
\midrule
Qwen3-0.6B-Base & 15.64 & \textbf{15.23} & \textbf{15.23} ($\gamma^*\text{=}\infty$) \\
Qwen3-1.7B-Base & 11.91 & 11.59 & \textbf{10.36} ($\gamma^*\text{=}0$) \\
\bottomrule
\end{tabular}
\end{table}

Table~\ref{tab:axcore} compares AxCore using its original constant compensation, additional bias-only correction, or additional \METHOD{} compensation on Qwen3 models.
The bias-only variant fixes $\alpha_m=1$ and sets $\gamma=0$ in Eq.~\eqref{eq:regularized_obj}, fitting only $\beta_m$.
This yields the same correction as the $\gamma=\infty$ endpoint.
For \mbox{Qwen3-0.6B{-Base}}, selection chooses the bias-only endpoint $\gamma^*=\infty$, reducing PPL from 15.64 to 15.23.
For \mbox{Qwen3-1.7B{-Base}}, unregularized scale-and-bias fitting with $\gamma^*=0$ reduces PPL from 11.91 to 10.36.
These results show that \METHOD{} achieves notable PPL reductions in LLMs using FP AxMs.

\FloatBarrier
\section{Conclusion}\label{sec:conclusion}

We presented \METHOD{}, a training-free error compensation method
for AxMs in transformer accelerators.
\METHOD{} fits per-channel scale and bias parameters from a small calibration set using regularized closed-form regression.
On ViTs, \METHOD{} improves average accuracy by 0.53\% over a training-based method, TransAxx, with a speedup of $11.1\times$.
On Llama-2-7B, \METHOD{} keeps PPL and zero-shot accuracy close to the exact baseline for all tested AxMs, while the corresponding systolic-array cores reduce area, delay, and power significantly.

\bibliographystyle{IEEEtran}
\bibliography{reference}
\end{document}